\documentclass[prb,preprint,aps]{revtex4-2} 

\usepackage{amsmath}  
\usepackage{amsfonts} 
\usepackage{graphicx} 
\usepackage{comment}
\usepackage[normalem]{ulem}
\usepackage{color}

\begin{document}

\title{Local Accounts of the GHZ Experiment}

\author{Mateus Pletsch}
\author{David Möckli}
\affiliation{Instituto de F\'{i}sica, Universidade Federal do Rio Grande do Sul, 91501-970 Porto Alegre, Brazil}

\date{\today}

\begin{abstract}
Bell-type no-go theorems, and particularly the Greenberger–Horne–Zeilinger (GHZ) experiment, are widely regarded as decisive arguments for quantum nonlocality. Yet, a recent survey shows that many working physicists adopt interpretations such as — QBism, relational quantum mechanics, and Everettian mechanics —  that  endorse some form of locality. 
In this paper, we analyze the GHZ experiment in the Heisenberg picture, where the structure of quantum correlations is especially transparent. The Heisenberg picture reveals qubit descriptors containing distributed instructions that influence experimental outcomes, but which are multi-valued and not hidden variables in the sense assumed by Bell. 
We then interpret these results in the contexts of QBism, relational quantum mechanics, and Everettian mechanics. While these interpretations differ in their metaphysical commitments — ranging from subjective Bayesianism, to perspectival realism, to strong realism — they all provide consistent local accounts of the GHZ correlations. Our analysis highlights that the usual textbook association of quantum theory with nonlocality rests on assumptions about classical realism that many contemporary interpretations reject. 
\end{abstract}

\maketitle 


\section{Introduction} 

By the completion of a century of quantum theory, a recent survey targeting quantum physicists reveals that the interpretations adopted by researchers vary substantially \cite{Gibney2025}. 
36\%, among which many are unconfident, adhere to
the Copenhagen interpretation \cite{Petersen1963}, despite its instrumentalist philosophy, anthropocentricity, and non-universality.
Copenhagen is followed by 17\% of the fast-growing epistemic or information-based approaches, such as QBism \cite{Schack2001,fuchs2019,DeBrota2020}, which has a clear Bayesian epistemology but remains anthropocentric.
In a close third position, with 15\%, come interpretations of unitary quantum theory, such as Everettian mechanics \cite{saunders2010,Wallace2012,Dewitt_Bryce_2016} and consistent histories approaches \cite{Griffiths2001}, which adopt a realist stance. 
With only 4\% so far, but likely on an upward trend, relational quantum mechanics — where realism is perspectival — is also gaining attention \cite{Rovelli1996,Smerlak2007,Adlam2023}.

The above-mentioned approaches are currently the main interpretations of quantum mechanics. Other popular approaches include modifications of quantum theory, such as Bohmian mechanics (7\%) \cite{bohm1952}, spontaneous-collapse theories (4\%) \cite{Bassi2013}, and superdeterminism (1\%) \cite{Hossenfelder2020}, among others which complete the percentages.

If we focus on the unmodified textbook quantum interpretations only (Copenhagen, QBism, Everett, and relational), 50\% (Copenhagen) describe quantum mechanics as a non-local theory, whereas the other 50\% (QBism, Everett, and relational) view quantum mechanics as local; although one has to be careful what is meant by \textit{local} in each case \cite{Ney2026}. 
This statistic contrasts with the apparent teaching of Bell's theorem in textbooks \cite{Gottfried2004,Ballentine2013,Griffiths2018,Sakurai2020}, which often presents the conclusion that quantum theory must be non-local.

Bell-type no-go theorems remain the most powerful theoretical tools for classifying quantum interpretations based on their properties. The first of its kind appeared in Bell's seminal 1964 work \cite{bell64}, as a response to the historic Einstein–Podolsky–Rosen (EPR) paper \cite{Einstein1935}. This initial theorem specifically applied to hidden variable theories, not to quantum theory itself. Later iterations, such as those published in 1975 \cite{Bell1975,bell_2004}, extended the analysis to quantum theory. Today, the most didactically curated versions include the CHSH inequality \cite{Clauser1969}, and perhaps in its strongest form, the GHZ experiment \cite{Greenberger1989,Greenberger1990,Mermin1990}.

The GHZ experiment is the strongest theorem in favor of non-locality, as it is a single-run deterministic experiment that dispenses with quantum probabilities.
But if currently half of the quantum interpretations (QBism, Everett, and relational) view quantum mechanics as local, then they should be able to provide a local account of the GHZ experiment.

We emphasize that the GHZ experiment within an Everettian bias in the Heisenberg picture has already been discussed in Ref.~\cite{Horsman2007}; hence, there is no mathematical novelty here. Our contribution, if any, lies in contextualizing the subject beyond the Everettian view.
Furthermore, we assume that the reader is familiar with a textbook-level discussion of the GHZ experiment and has heard of descriptors in the Heisenberg picture. If not, we recommend Ref. \cite{Mermin1990} for the GHZ experiment and Ref. \cite{Bedard2021} for an introduction to descriptors.
Additionally, the discussion of the interpretations is rather direct, assuming that the reader knows the basic tenets of Copenhagen, QBism, relational quantum mechanics, and Everettian quantum mechanics.

In Sec. \ref{sec:locality} we distinguish the principle of locality as usually attributed to Einstein \cite{einstein1949}, from Bell locality that is commonly used as an assumption for no-go theorems \cite{bell_2004}.
In Sec. \ref{sec:ghz_schrod} we review the GHZ experiment in the Schrödinger picture formulated with three qubits. 
In Sec. \ref{sec:heisenberg} we present an analysis of the GHZ experiment in the Heisenberg picture, where the local account is most transparent.
In Sec. \ref{sec:discussion} we discuss the mathematical formalism in the context of QBism, Everettian mechanics, and relational mechanics.

\section{The principle of locality and Bell locality \label{sec:locality}}

We wish to be precise when referring to \textit{locality}, as there exist related but inequivalent notions of locality in the literature. 
A theory is said to satisfy the \textit{principle of locality} if a complete description of a composite system can be obtained from the complete descriptions of its subsystems, and if, under these circumstances, a manipulation of one subsystem has no effect on the other whenever the two are spatially separated.
A formal definition of the \textit{principle of locality} may be expressed as \cite{Deutsch2015}:
\begin{quote}
There exists a mode of description such that the state of the combined system $A \oplus B$, for any two subsystems $A$ and $B$, is the pair $(x,y)$, where $x$ is the state of $A$ and $y$ is the state of $B$, and any operation on $A$ can change only $x$ and not $y$.
\end{quote}
This is what is usually meant by \textit{no action at a distance}.

In the context of Bell-type no-go theorems, a more restrictive condition, known as \textit{Bell locality} or \textit{factorizability}, is often introduced \cite{Myrvold2024}. 
For tripartite systems, such as the GHZ experiment,
it is expressed as
\begin{equation}
    p_{a,b,c}(s,t,u \mid \lambda) \;=\; p^1_{a}(s \mid \lambda)\, p^2_{b}(t \mid \lambda)\, p^3_{b}(u \mid \lambda).
    \label{eq:factorizability}
\end{equation}
Here $a, b, c$ denote the measurement settings chosen by three distant observers, $s, t$, $u$ are the respective measurement outcomes, $\lambda$ represents the complete specification of the underlying state of the system (sometimes interpreted as hidden variables), $p_{a,b,c}(s,t ,u\mid \lambda)$ is the joint probability of obtaining outcomes $s$, $t$ and $u$ given the settings and $\lambda$, and $p^1_{a}(s \mid \lambda)$, $p^2_{b}(t \mid \lambda)$ and $p^3_{c}(t \mid \lambda)$ are the corresponding marginal probabilities, conditioned only on the local setting and $\lambda$. 

This condition requires that, once the full state $\lambda$ is specified, the outcomes in the space-like separated regions become statistically independent. 
It is important to note, however, that \textit{Bell locality} is not simply \textit{the principle of locality}. Rather, it is a formal condition derived from locality together with additional assumptions -- such as the idea that correlations must be accounted for by common causes contained in $\lambda$, and the assumption that the choice of measurement settings is statistically independent of $\lambda$.

In Sec. \ref{sec:heisenberg}, we will see that quantum mechanics does have a description that is consistent with the \textit{principle of locality}, but lacks the \textit{factorizability} property.

\section{The GHZ experiment \label{sec:ghz_schrod}}

We use the language of quantum computing to review the GHZ experiment, which can be formulated for three or more qubits \cite{Greenberger1989,Greenberger1990,Mermin1990}.
Consider the following setup. Three entangled qubits are prepared in the state
\begin{align}
|\Psi_\mathrm{GHZ}\rangle = \frac{|000\rangle + |111\rangle}{\sqrt{2}},
\label{eq:ghz_state}
\end{align}
which we label \(A\), \(B\), and \(C\). Each qubit is measured by a corresponding detector, denoted \(D_A\), \(D_B\), and \(D_C\). The detectors are identical and can measure either the \(\sigma_x\) or the \(\sigma_y\) observable of their respective qubits. We consider only two simple special cases:

\begin{enumerate}
    \item \(D_A\) measures \(\sigma_x\), while \(D_B\) and \(D_C\) measure \(\sigma_y\). In this case, the expectation value of the product of the three qubit observables has the definite value \(\left\langle (\sigma_x)_A (\sigma_y)_B (\sigma_y)_C \right\rangle = -1\).
    \item All detectors measure \(\sigma_x\). In this case, the expectation value is also definite, but has the value \(\left\langle (\sigma_x)_A (\sigma_x)_B (\sigma_x)_C \right\rangle = 1\).
\end{enumerate}

Whereas the expectation value of each individual observable is probabilistic, for instance $\langle \sigma_x\rangle_A=0$, the expectation value of the product of the three qubit observables is deterministic, but crucially depends on the choice of observables measured.
Now, if there were an \textit{instruction set} (a specific model of single-valued hidden variables $\lambda$), as adapted from computer science by Mermin~\cite{Mermin1990}, that determined the outcomes independently of the detectors’ choices, the two cases described above would yield a paradox. 
In the following section, we present the GHZ experiment within the Heisenberg picture of quantum mechanics. As we will show, this framework does reveal an \textit{instruction}; however, it is not of the hidden-variable type envisioned by Mermin, because although the instruction determines the tripartite expectation value, it does not determine the individual outcomes.

\section{The Heisenberg picture \label{sec:heisenberg}}

\begin{figure}
\centering
\includegraphics[width = 0.98\textwidth]{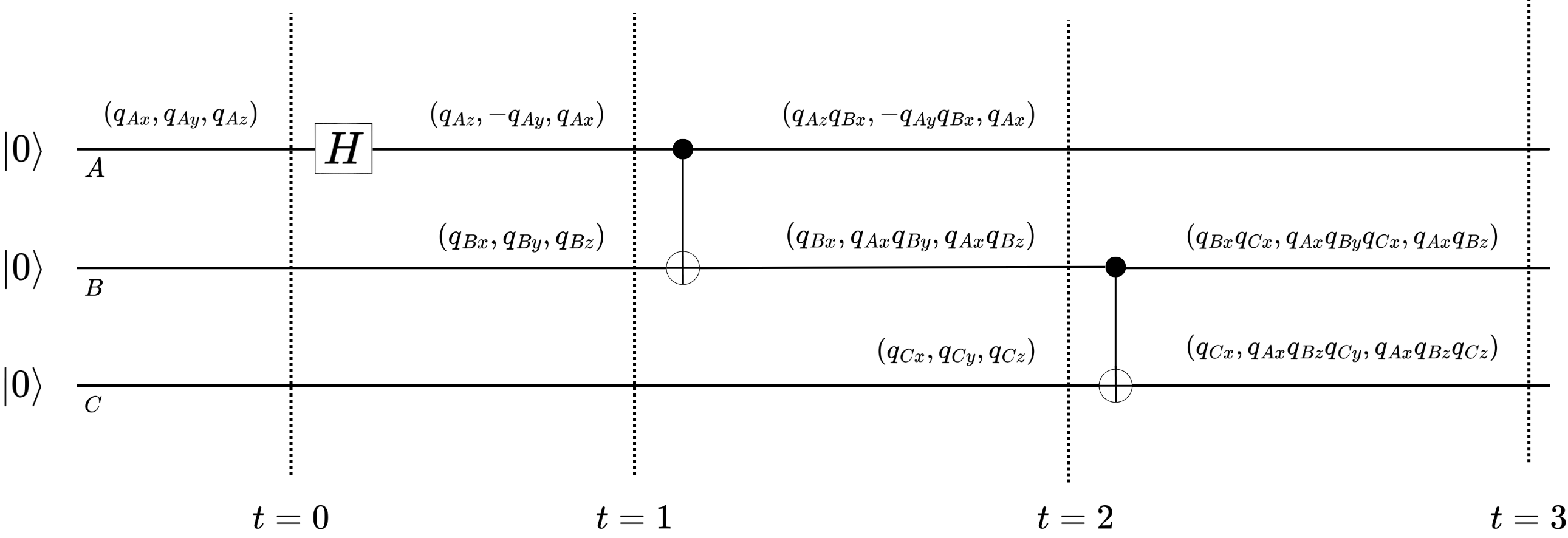}
\caption{
A quantum circuit that generates the GHZ entangled state. Each qubit line is annotated with locally specified descriptors, illustrated in a style adapted from Ref. \cite{Bedard2023}.
}
\label{fig:ghz}
\end{figure}

To reveal the \textit{instruction} that is explicit in the Heisenberg picture, it is useful to analyse how the entangled GHZ state in Eq. \eqref{eq:ghz_state} is generated. Suppose that at time $t=0$ the three qubits are initialized in the state $|\Psi_0\rangle=|000\rangle$. In the Heisenberg picture, the state $|\Psi_0\rangle$ remains unchanged, and it is the three qubit observables that are evolved in time. The complete set of Heisenberg observables of qubit $A$ at time $t=0$ are given by the \textit{descriptor} of $A$ at time $t=0$:
\begin{align}
\mathbf{q}_A^{(0)}=\left(q_{Ax},q_{Ay},q_{Az}\right)\equiv (\sigma_x,\sigma_y,\sigma_z)_A,
\end{align}
where $\{\sigma_x,\sigma_y,\sigma_z\}$ are the Pauli matrices, and analogous expressions hold
for $\mathbf{q}_B^{(0)}$ and $\mathbf{q}_C^{(0)}$. For completeness, we include the observable $\sigma_z$, although the detectors ultimately measure only the $x$ and $y$ observables. 

In the Schrödinger picture, the GHZ state $|\Psi_\mathrm{GHZ}\rangle = (|000\rangle + |111\rangle)/\sqrt{2}$ is obtained by applying a sequence of operations on $|\Psi_0\rangle$. 
First,
a Hadamard gate $H$ to $A$, then a controlled-not gate to $A$ (control) and $B$ (target), followed by another controlled-not to $B$ (control) and $C$ (target);  see Fig. \ref{fig:ghz}. 

In the Heisenberg picture, the Hadamard evolves the qubit $A$ as \cite{Hayden2000,Bedard2021,Kuypers2021}
\begin{align}
H:\quad \mathbf{q}_A^{(t+1)}=\left(q_{Az}^{(t)},-q_{Ay}^{(t)} ,q_{Ax}^{(t)}\right ).
\end{align}
The controlled-not evolves the control $C$ and target qubits $T$ as
\begin{eqnarray}
    \mathrm{controlled-not}:\quad  &\mathbf{q}_C^{(t+1)} = & \left(q_{C x}^{(t)} q_{T x}^{(t)}, q_{C y}^{(t)} q_{T x}^{(t)},q_{C z}^{(t)}\right); \nonumber \\
    &  \mathbf{q}_T^{(t+1)}= & \left(q_{T x}^{(t)}, q_{T y}^{(t)} q_{C z}^{(t)}, q_{T z}^{(t)} q_{C z}^{(t)} \right). 
\label{eq:cnot}
\end{eqnarray}
Therefore, following the entangling protocol, the GHZ descriptors for the qubits are:
\begin{align}
    &\mathbf{q}_A^{\mathrm{GHZ}}=\left(q_{Az}\uwave{q_{Bx}}, -q_{Ay}\uwave{q_{Bx}},q_{Ax}\right); \notag \\
&\mathbf{q}_B^{\mathrm{GHZ}}=\left(q_{Bx}\dashuline{q_{Cx}},q_{By}\underline{q_{Ax}}\dashuline{q_{Cx}},q_{Bz}\underline{q_{Ax}}\right); \notag \\
    & \mathbf{q}_C^{\mathrm{GHZ}}=\left(q_{Cx},q_{Cy}\uwave{q_{Bz}}\underline{q_{Ax}},q_{Cz}\uwave{q_{Bz}}\underline{q_{Ax}}\right).
    \label{eq:ghz_descriptors}
\end{align}
The notation $\underline{A}$ (underline) indicates information about qubit $A$ that is available in other qubits in the GHZ state. Similarly, $\uwave{B}$ (wavy underline) and $\dashuline{\,C\,}$ (dashed underline) denote information originating from $B$ and $C$, respectively. 
Crucially, all underlined terms are in fact \textit{instructions} sent to other qubits that affect combined expectation values, but they are not hidden variables, since they do not pre-determine the outcomes.

In contrast to Eq. \eqref{eq:factorizability},
we may verify that the expectation values (or probabilities) lack the factorizability property:
\begin{align}   
\left\langle q_{A,x}^{\mathrm{GHZ}}q_{B,x}^{\mathrm{GHZ}}q_{C,x}^{\mathrm{GHZ}}\right\rangle\neq \left\langle q_{A,x}^{\mathrm{GHZ}}\right\rangle \left\langle q_{B,x}^{\mathrm{GHZ}}\right\rangle \left\langle q_{B,x}^{\mathrm{GHZ}}\right\rangle ,   
\end{align}
which shows the tripartite entanglement in the Heisenberg picture. 

As in the two cases discussed earlier:
\begin{enumerate}
    \item $D_A$ measures $q_{A,x}^{\mathrm{GHZ}}$, $D_B$ measures $q_{B,y}^{\mathrm{GHZ}}$, and $D_C$ measures $q_{C,y}^{\mathrm{GHZ}}$, such that\\ $\left\langle q_{A,x}^{\mathrm{GHZ}}q_{B,y}^{\mathrm{GHZ}}q_{C,y}^{\mathrm{GHZ}}\right\rangle =-1$.
    \item $D_A$ measures $q_{A,x}^{\mathrm{GHZ}}$, $D_B$ measures $q_{B,x}^{\mathrm{GHZ}}$, and $D_C$ measures $q_{C,x}^{\mathrm{GHZ}}$, giving \\$\left\langle q_{A,x}^{\mathrm{GHZ}}q_{B,x}^{\mathrm{GHZ}}q_{C,x}^{\mathrm{GHZ}}\right\rangle =1$.
\end{enumerate}
These measurement of course agree with those predicted in the Schrödinger picture, but the Heisenberg picture reveals \emph{why} different measurement choices yield different outcomes.
The reason is that each combined measurement choice accesses different pre-existing instructions. 
Moreover, from each locally specified qubit descriptor in Eq. \eqref{eq:ghz_descriptors}, together with the Heisenberg state $|\Psi_0\rangle$, the global density matrix can be reconstructed \cite{Bedard2023}, which is why the Heisenberg picture is a local mode of description that aligns with the \textit{principle of locality}, and yet violates Bell inequalities.

\section{Discussion \label{sec:discussion}}

In Sec. \ref{sec:heisenberg}, we presented the GHZ experiment in the Heisenberg picture of quantum mechanics, avoiding strong philosophical claims. We now interpret the same formalism from the perspectives of QBism, relational quantum mechanics, and Everettian quantum mechanics. Although these interpretations differ in their underlying philosophies of science, they all reject the notion of \textit{action at a distance}.
We aim to present each interpretation as its proponents would, while closing each subsection with the main criticisms raised against it.

\subsection{Quantum Bayesianism (QBism)}

For QBists, the mathematical formalism of quantum mechanics—whether in the Schrödinger or Heisenberg picture—represents the personal, subjective judgments of the agent using it \cite{fuchs2019,DeBrota2020}. While the classical agent is, by definition, separate from the quantum system (similar to the Copenhagen interpretation), QBism departs from Copenhagen by lacking a wave function collapse. Instead, a measurement simply leads to a Bayesian probability update of the agent's knowledge \cite{Schack2001}.

Even though the Heisenberg picture (Eq. \eqref{eq:ghz_descriptors}) might suggest a physical process of information transfer between qubits, the GHZ descriptors primarily serve a normative role for the agent in QBism. For QBists, the central elements aren't observables or wavefunctions; instead, they are the probabilities an agent \textit{gambles} on when making a specific measurement.

In the GHZ experiment, all probabilities are 100\%, which typically signifies certainty. While the GHZ experiment's agent, by assigning 100\% to the two possible tripartite expectation values, indeed reflects their maximum confidence in those outcomes, this doesn't imply an underlying physical process guarantees that result.

A common criticism QBism faces is that abstaining from ontological claims does not by itself dispose of the \textit{reality criterion}: in the GHZ experiment the agent assigns probability one, and QBism must maintain that even certainty is a personal judgment with no underlying fact that makes it true. The perfect GHZ correlations are then left unexplained rather than locally explained. Locality is thus obtained almost trivially, since the theory is silent about what happens at the distant detectors, a silence that some regard as a form of solipsism. Second, the agent is a primitive that lies outside the scope of the theory: there is no criterion for what qualifies as an agent, and it remains unclear why different agents should come to agree in their state assignments. Third, although QBists reject the instrumentalist label in favor of a \textit{participatory realism}, this remains a program; so far QBism has not committed to an ontology that specifies what the world must be like for the Born rule to be the correct normative guide for agents.

\subsection{Relational quantum mechanics (RQM)}

In its initial formulation, RQM is a theory concerning the relations and acquisition of information between quantum subsystems, and it was naturally formulated in the Heisenberg picture \cite{Rovelli1996}.
Like QBism, RQM is probabilistic but departs from it by grounding the theory not in classical agents, which instead emerge from universal quantum subsystems. An agent in RQM only recognizes facts acquired relative to that particular agent, thereby also weakening the realism criterion. A perspectival form of realism remains possible \cite{Massimi2022}, permitting two different observers to provide different accounts of the same physical system.

Because facts derive from pairwise interactions that allow for information exchange, RQM abstains from making assertions about subsystems that are not involved a particular interaction.
Consequently, directly applying it to multi-party observables, such as the expectation value for the GHZ state involving three parties, is incongruous.
In the relational view, a GHZ expectation value would only be accessible to a fourth detector, $D_D$. This detector, by interacting pairwise with ${D_A, D_B, D_C}$, could establish the GHZ expectation value as a fact, but only from $D_D$'s perspective.
The fact that ${D_A, D_B, D_C}$ themselves must abstain from establishing GHZ-type correlations allows relational quantum mechanics to remain local, as all information is acquired locally through pairwise interactions \cite{Smerlak2007}.
This abstention from joint statements by ${D_A, D_B, D_C}$, and the requirement of an additional party $D_D$, is known in relational mechanics as the \textit{relativity of comparisons postulate} \cite{Adlam2023}.

Motivated by Wigner's friend-type scenarios and concerns about the evolution of a single observer's memory, the strict perspectival nature of relational quantum mechanics is being refined, with possible consequences for its status as a local theory \cite{Adlam2023}.
Recently, Adlam and Rovelli (Ref. \cite{Adlam2023}) proposed replacing the \textit{relativity of comparisons postulate} with the so-called \textit{cross-perspective links postulate}. In its simplified form, this new postulate holds that information must be instantiated in physical systems and that the same information is accessible to other systems via physical interactions \cite{DiBiagio2022}.
One consequence of this change is the emergence of a type of nonlocality. However, this nonlocality does not constitute \textit{action at a distance}, meaning \textit{the principle of locality} is still retained.

A common objection to RQM is that, since RQM retains universal unitary evolution and relativizes facts to systems much as Everett's original formulation relativizes states, it amounts to Everettian mechanics with a sparse ontology, in which only the interaction events relative to a given system are deemed real.

\subsection{Everettian quantum mechanics}

The Everettian theory \cite{Everett1957}, also known as the \textit{many-worlds interpretation}, is the literal, realistic, and deterministic interpretation of the mathematical formalism \cite{saunders2010,Wallace2012,Dewitt_Bryce_2016}.
A physical consequence of interpreting the theory literally is that the universe is composed of strata containing a vast amount of fungible, identical information, which differentiate (or foliate) through physical interactions. On a macroscopic, coarse-grained level, these strata evolve into so-called \textit{worlds} that have a quasi-classical character \cite{Hayden2000,Deutsch2012,Deutsch2015,Bedard2021,Kuypers2021}.

To examine what happens in the GHZ experiment in the Schrödinger picture when all detectors measure the $\sigma_x$ observable, it is instructive to rewrite the GHZ state in Eq. \eqref{eq:ghz_state} in the eigenbasis of $\sigma_x$
\begin{align}
|000\rangle = \frac{1}{(\sqrt{2})^3}\left(|+\rangle+|-\rangle\right)^ {\otimes 3};\quad |111\rangle = \frac{1}{(\sqrt{2})^3}\left(|+\rangle-|-\rangle\right)^ {\otimes 3},
\end{align}
such that
\begin{align}
|\Psi_\mathrm{GHZ}\rangle 
= \tfrac{1}{2}\Big(
|+++\rangle 
+ |+--\rangle 
+ |-+-\rangle 
+ |--+\rangle
\Big).    
\label{eq:sigmax}
\end{align}
The four terms (relative states) in Eq. \eqref{eq:sigmax} indicate four \textit{worlds}, in all of which the product of the $\sigma_x$ eigenvalues gives $1$. 

It is however the Heisenberg picture description of Sec. \ref{sec:heisenberg} that reveals the information flow between subsystems \cite{Hayden2000}. 
By examining the $x$ components of the GHZ descriptors in Eq. \eqref{eq:ghz_descriptors} and Fig. \ref{fig:ghz}, which are used to form the GHZ expectation value, the Everettian description states that $A$ stores a copy of the $x$ component of $B$, acquired when $A$ and $B$ locally interacted via a controlled-not gate. Even if $A$ and $B$ later separate into spatially distinct regions, the stored information remains intact as long as no further interactions occur. Likewise, qubit $B$ stores the $x$ component of $C$, obtained through its interaction with $C$. 
Moreover, the flow of information is entirely local \cite{Hayden2000}, yet multi-valued. However, because the copied information is not of the hidden variable type — as required by the assumptions of Mermin \cite{Mermin1990} - and Bell-type theorems — this situation is classified as Bell-nonlocal, but is in no way physical nonlocality. 

The most persistent criticism of Everettian mechanics concerns probability. In a deterministic theory in which every outcome occurs, it is unclear what probability means and why it should be given by the Born rule rather than, for instance, by branch counting. The decision-theoretic derivation and approaches based on self-locating uncertainty address these issues, but only by supplementing the theory with rationality or indifference axioms that critics find neither compelling nor part of the bare formalism, which undermines the claim that the theory is unitary quantum mechanics and nothing else.

\section{Conclusion}

Bell-type experiments, such as the GHZ experiment, typically assume a form of classical realism associated with deterministic instruction sets that determine the experimental outcomes. In quantum theory, however, no such instruction set exists. Instead, the Heisenberg picture reveals pre-existing instructions in the form of matrices, which are inherently multi-valued, which allows them to determine the combined expectation values, but not the individual outcomes.
QBism rejects the reality assumption altogether, thereby preserving a local epistemic description. Relational quantum mechanics weakens the reality requirement but acknowledges the existence of cross-perspective links.
Everettian mechanics, by contrast, embraces realism in its strongest form; yet, because this realism is multi-valued, it avoids the Bell-type realism assumptions while still maintaining locality.
Thus, a range of interpretations beyond Copenhagen — despite their contrasting philosophical foundations — converge on the view that quantum mechanics lacks action at a distance.

\begin{acknowledgments}
The authors thank Emerson Luna and Rodrigo Pimenta for the discussions and insightful comments. 
We acknowledge the funding from BIC UFRGS. 

\end{acknowledgments}

\bibliography{refs}

\end{document}